# A Confucian Relational Responsibility Framework for AI Governance

**Jooya Wong[1] [2], Richard Peter Bailey[1] and Shumin Ren[1]**

[1] UCSI University, Malaysia

[2] Chongqing College of Mobile Communication, China

Corresponding Author: Jooya Wong

Email: jooyawong@cqytxy.edu.cn

## ABSTRACT

Artificial intelligence increasingly operates through relationships among developers, model providers, platform providers, deploying institutions, professionals, users, policymakers, and regulators. Existing AI governance principles establish important standards concerning accountability, fairness, privacy, transparency, safety, and human oversight, while responsibility remains difficult to trace when outcomes emerge across multiple actors and dependencies. This exploratory theory and model development study develops the Confucian Relational Responsibility Framework, CRR, through conceptual analysis, governance translation, and scenario mapping. Five selected Confucian relational concepts are treated as a bounded conceptual sample and translated into governance categories: role into role responsibility, relationship into relational responsibility, ritual propriety into boundary setting responsibility, trustworthiness into trust responsibility, and coordination into coordinated accountability. CRR organises analysis through five dimensions: actors, relationships, scenarios, responsibilities, and mechanisms. The framework is illustrated through generative AI search, automated knowledge organisation, recommendation systems, AI literacy, and AI supported information environments. These conceptual applications show how responsibility questions can be linked to disclosure, human review, documentation, audit, training, monitoring, complaint procedures, and institutional review. CRR is proposed as an exploratory heuristic for analysing distributed accountability, with particular relevance to public knowledge institutions and information environments. It provides a conceptual baseline for later empirical, institutional, legal, and cross cultural evaluation.

# 1. INTRODUCTION

Artificial intelligence has become embedded in information access, knowledge systems, public services, education, digital platforms, and institutional decision environments. Large language models increasingly mediate search and question answering, semantic search reshapes information retrieval, recommendation systems influence what users encounter, automated cataloguing supports knowledge organisation, and AI supported information services assist users and professionals. These developments expand the operational role of AI across public knowledge institutions and educational information environments. They also make governance questions more closely connected to daily institutional practice and the conditions under which people obtain, interpret, and act on information.

Responsibility becomes difficult to allocate when AI related harms arise through several stages of design, provision, deployment, use, and oversight. A hallucinated answer in generative AI search may reflect model limitations, interface design, retrieval settings, institutional choices, and user interpretation. Biased recommendations can arise through data, optimisation choices, platform configuration, or weak monitoring. Culturally inappropriate classifications in automated knowledge organisation can involve inherited categories, model behaviour, professional review, and institutional policy. Privacy risks and unreliable information can similarly emerge through connected decisions. Accountability in such environments therefore requires analysis of how duties are distributed and how one actor depends on the conduct of another (Lechterman, 2023; Novelli et al., 2024).

Distributed AI governance involves a wide group of participants. Developers make design and data choices. Model providers establish capabilities, documentation, access conditions, and technical constraints. Platform providers shape interfaces, monitoring, content presentation, and user protection. Deploying institutions determine where systems are used, which safeguards apply, and who supervises outputs. Professionals interpret system outputs within domain practice. Users contribute through queries, verification, disclosure choices, and patterns of reliance. Policymakers and regulators define public requirements and accountability structures. Each role carries distinct duties, while the effects of those duties are produced through relationships across the AI lifecycle.

Existing AI governance principles provide important normative standards concerning transparency, fairness, safety, privacy, accountability, and human oversight (Floridi & Cowls, 2019; Jobin et al., 2019; UNESCO, 2021). Contemporary governance frameworks also address risk classification, institutional duties, lifecycle governance, and public oversight (European Union, 2024; OECD, 2024; United Nations, 2024). Comparative research indicates that shared AI ethics terms can carry different normative meanings across cultural and governance contexts, while Chinese academic debates show substantial engagement with globally recognised concerns alongside context specific priorities (Fung & Etienne, 2023; Zhu, 2024). Greater analytical clarity is still needed regarding how responsibility is generated, distributed, coordinated, and maintained when several organisations and professional roles jointly shape an AI enabled service. This question is especially visible in information and knowledge environments, where technical performance, public trust, professional judgement, privacy, access, and institutional accountability converge.

Confucian relational ethics offers conceptual resources for analysing this governance problem because it understands moral agency through roles, relationships, appropriate conduct, trustworthiness, and social coordination (Ames, 2011; Ames & Rosemont, 1998; Rosemont, 2015). Contemporary scholarship has extended Confucian and wider Chinese philosophical resources into technology ethics and AI ethics, including work on ritual, relational decision making, trustworthy AI, and culturally situated approaches to AI

(D’Ambrosio, 2023; Seok, 2024; Song, 2021; Wang, 2021; Wong, 2012, 2021, 2025; Wong & Wang, 2021). The present study uses role, relationship, ritual propriety, trustworthiness, and coordination as an initial and bounded conceptual sample. They are selected for their direct structural relevance to recurring governance problems involving role confusion, interdependence, procedural boundaries, public trust, and coordination across multiple actors. Other Confucian concepts, including benevolence, righteousness, and wisdom, remain relevant to AI ethics and can be examined in later extensions of the framework.

This study develops the Confucian Relational Responsibility Framework, CRR, as an exploratory analytical framework for AI governance. CRR maps responsibility across actors, relationships, scenarios, responsibilities, and mechanisms. AI governance is the primary theoretical field of the study, while library and information environments provide a main application context involving knowledge access, automated organisation, public trust, professional mediation, and institutional service. The framework serves as a heuristic conceptual baseline for examining responsibility questions. Claims about effectiveness, institutional feasibility, cultural transfer, and legal compatibility require later investigation.

The study addresses two research questions:

RQ1. How can selected Confucian relational concepts be translated into responsibility categories for AI governance?

RQ2. How can these categories be organised into a practical framework for analysing distributed responsibility across AI governance scenarios?

# 2. RELATIONAL RESPONSIBILITY IN AI GOVERNANCE

## 2.1 Distributed accountability as a governance problem

AI governance has developed around principles and institutional mechanisms that seek to make automated systems safer, fairer, more transparent, more accountable, and more compatible with human oversight. Comparative analyses of AI ethics guidelines have documented substantial convergence around such principles, even as implementation remains uneven across institutions and sectors (Floridi & Cowls, 2019; Jobin et al., 2019; Hagendorff, 2020). Current policy approaches further connect these principles to risk management, documentation, oversight, and institutional obligations (European Union, 2024; OECD, 2024; United Nations, 2024).

For responsibility analysis, the central difficulty lies in the structure of AI systems as socio technical arrangements. Models, data, interfaces, professional workflows, institutional policies, vendor contracts, and user practices can all influence an outcome. Accountability therefore concerns more than identifying a final decision maker. It also concerns identifying which actors had relevant capacities, which relationships created duties, where boundaries should have been set, which forms of evidence are required for review, and how responsibility remains connected across time. Work on accountability in AI governance and AI auditing similarly emphasises answerability, documentation, review, and institutional processes (Lechterman, 2023; Mökander, 2023; Novelli et al., 2024).

Information and knowledge environments make these questions concrete. A library may deploy a search assistant supplied by an external platform and built on a model provided by another company. Information professionals may set local prompts, retrieval sources, review rules, and user guidance. Users may rely on the output for learning or research. Regulators and institutional leaders may impose data or disclosure requirements. The resulting service is governed through a network of connected choices. CRR focuses on this network and asks how responsibility can be mapped across it without dissolving individual or institutional duties into vague collective responsibility.

### 2.2 Confucian relational concepts as analytical resources

Confucian role ethics treats persons as situated within relationships and social roles that carry differentiated expectations and obligations (Ames, 2011; Ames & Rosemont, 1998; Rosemont, 2015). Previous work has also brought Confucian role ethics into robot ethics and human robot interaction, including studies of role based moral agency, moral communication, and moral advice (Kim et al., 2021; Zhu et al., 2019; Zhu et al., 2020). These studies provide precedents for using role based reasoning in contemporary AI contexts. CRR develops the governance dimension by examining duties held by developers, providers, institutions, professionals, users, and regulators.

Role identifies differentiated duties associated with stakeholder position. Relationship directs attention to interaction, dependency, and reciprocal effects, a concern developed in Confucian analysis of AI mediated decisions and consent (Wong, 2021). Ritual propriety, commonly expressed through the concept of li, supplies a vocabulary for appropriate boundaries, procedures, and conduct and has been developed as a resource for philosophy of technology (Wang, 2021). Trustworthiness concerns obligations that support credible and dependable relationships and has been examined directly in Confucian accounts of trustworthy AI (Wong, 2025). Coordination concerns the organisation of responsibility across connected actors and institutional practices, consistent with broader Confucian discussions of harmony and technology (Song, 2021; Wong & Wang, 2021). These five concepts are selected because each can be connected to a recurring AI governance problem. The selection is purposive and interpretive. Other Confucian concepts may contribute to future extensions of CRR.

The framework uses these philosophical resources as analytical inputs. It does not make a historical claim that classical Confucian texts anticipated artificial intelligence. It also leaves room for rights based, legal, professional, and technical governance approaches. Comparative work on AI ethics further cautions against assuming that shared terminology carries identical normative meaning across contexts (Fung & Etienne, 2023). The purpose here is to construct a relational vocabulary for tracing responsibility across contemporary AI systems.

## 3. METHODOLOGY

### 3.1 Research design

This paper is an exploratory theory and model development study in AI governance. The research design combines three stages: conceptual analysis, governance translation, and scenario mapping. Stages 1 and 2 address RQ1 by selecting relational concepts according to explicit sampling criteria and translating them into five responsibility categories. Stage 3, together with the framework construction in Section 4, addresses RQ2 by organising those categories through five analytical dimensions and illustrating their use in selected AI scenarios. CRR is treated as a heuristic conceptual baseline whose analytical utility, institutional feasibility, and broader applicability require later empirical and legal evaluation.

The study draws on established works in Confucian role ethics and technology ethics for its conceptual basis (Ames, 2011; Ames & Rosemont, 1998; Rosemont, 2015; Wang, 2021; Wong, 2012, 2021, 2025;

Wong & Wang, 2021). It also situates the framework within wider Chinese philosophical engagement with AI ethics (D’Ambrosio, 2023; Seok, 2024; Song, 2021) and places the translated categories in dialogue with established AI governance concerns including accountability, transparency, privacy, safety, human oversight, audit, and institutional responsibility (Floridi, 2013; Coeckelbergh, 2020; Lechterman, 2023; Mökander, 2023; Novelli et al., 2024). The methodological objective is a transparent and internally coherent conceptual construction. The study makes no empirical claim concerning stakeholder acceptance, causal effects, or governance outcomes.

## 3.2 Stage 1. Conceptual analysis

The first stage uses purposive conceptual sampling to identify Confucian concepts with direct structural relevance to distributed AI governance. Three inclusion criteria guide the exploratory selection. A concept must illuminate a recurring responsibility problem, support a distinguishable analytical function, and allow a plausible connection to governance practice without claiming direct historical equivalence. Role is selected for differentiated duties linked to position and capacity (Ames, 2011; Zhu et al., 2019). Relationship addresses duties arising through interaction and dependency (Wong, 2021). Ritual propriety addresses boundaries and procedures for disclosure, consent, review, and sensitive applications, with ritual technicity providing a bridge to technology ethics (Wang, 2021). Trustworthiness addresses reliability and public trust and has been connected directly to trustworthy AI (Wong, 2025). Coordination addresses fragmented accountability across records, monitoring, reporting, and review, drawing on Confucian discussions of harmony and coordinated relations (Song, 2021; Wong & Wang, 2021).

The selection is intentionally bounded. Benevolence, righteousness, wisdom, and other Confucian concepts carry substantial normative importance, yet they require additional interpretive steps before they can be distinguished as structural responsibility categories in the present model. Their exclusion from this baseline reflects the scope of the exploratory study. Existing Confucian AI and technology ethics provides the conceptual background for the selected sample (D’Ambrosio, 2023; Seok, 2024). The responsibility categories developed in CRR are governance translations constructed for this study and remain open to later refinement, expansion, and comparative evaluation.

## 3.3 Stage 2. Governance translation

The second stage applies a lightweight Governance Translation Protocol to convert the selected philosophical concepts into contemporary responsibility categories. The protocol has three steps. Step 1, semantic extraction, identifies the central normative or functional dimension of each concept from the cited philosophical literature. Step 2, structural alignment, connects that dimension to a recurring vulnerability in distributed AI governance, such as role ambiguity, dependency, boundary crossing, unreliable information, or fragmented oversight. Step 3, mechanism operationalisation, identifies institutional forms through which the responsibility can become visible and reviewable, including disclosure rules, human review, documentation, monitoring, audit, escalation, and complaint procedures.

Applying this protocol, role becomes role responsibility, relationship becomes relational responsibility, ritual propriety becomes boundary setting responsibility, trustworthiness becomes trust responsibility, and coordination becomes coordinated accountability. The mapping is exploratory and heuristic. It establishes functional correspondences for governance analysis without asserting semantic identity between classical ethical vocabulary and contemporary legal or policy language. Each category must identify a distinct responsibility question and connect that question to mechanisms that an institution can document, assign, monitor, or review.

Together, these five translated categories form the exploratory responsibility vocabulary developed for RQ1; Table 1 records their governance functions and application examples.

| Confucian concept | Governance translation | AI governance function | Application |
| --- | --- | --- | --- |
| Role | Role responsibility | Clarifies differentiated obligations according to stakeholder position and capacity. | Developers document design choices; providers communicate model conditions; deploying institutions define use conditions; professionals supervise domain use. |
| Relationship | Relational responsibility | Identifies duties generated through interaction, dependency, and shared influence across actors. | Maps dependencies among model providers, platforms, institutions, professionals, users, and regulators in AI supported services. |
| Ritual propriety | Boundary setting responsibility | Defines appropriate limits, procedures, disclosure practices, consent requirements, human review, and sensitive use restrictions. | Sets review rules for generative AI search, automated knowledge organisation, data use, and high sensitivity information contexts. |
| Trustworthiness | Trust responsibility | Connects reliability, explainability, verifiability, transparency, and human challenge to institutional and public trust. | Supports source checking, uncertainty communication, correction routes, explainable data practices, and reviewable decisions. |
| Coordination | Coordinated accountability | Connects distributed duties through documentation, monitoring, audit, reporting, and institutional governance. | Uses records, incident monitoring, vendor documentation, audit, complaint procedures, and institutional review to maintain accountability. |

*Table 1. Outputs of the governance translation protocol from selected Confucian relational concepts to CRR responsibility categories*

### 3.4 Stage 3. Scenario mapping

The third stage uses scenario mapping to examine how the translated categories can organise responsibility analysis across generative AI search, automated cataloguing and knowledge organisation, recommendation systems, AI literacy, and platform based information environments. The scenarios are selected purposively according to three criteria: substantial dependence among multiple actors, a strong requirement for institutional or public trust, and recurring distributed failure modes involving reliability, bias, privacy, disclosure, oversight, or accountability. Public knowledge and educational information environments are especially useful for this exploratory purpose because technical providers, institutions, professionals, and users frequently share influence over the same service.

Scenario mapping operates as a set of structured conceptual probes. Each scenario asks three questions: what AI use is being governed, which responsibility question arises from the relevant roles and dependencies, and which governance response could make that responsibility visible and reviewable. The exercise examines the analytical utility of the CRR dimensions at a conceptual level. It provides no empirical test of causal effects, governance performance, or institutional outcomes.

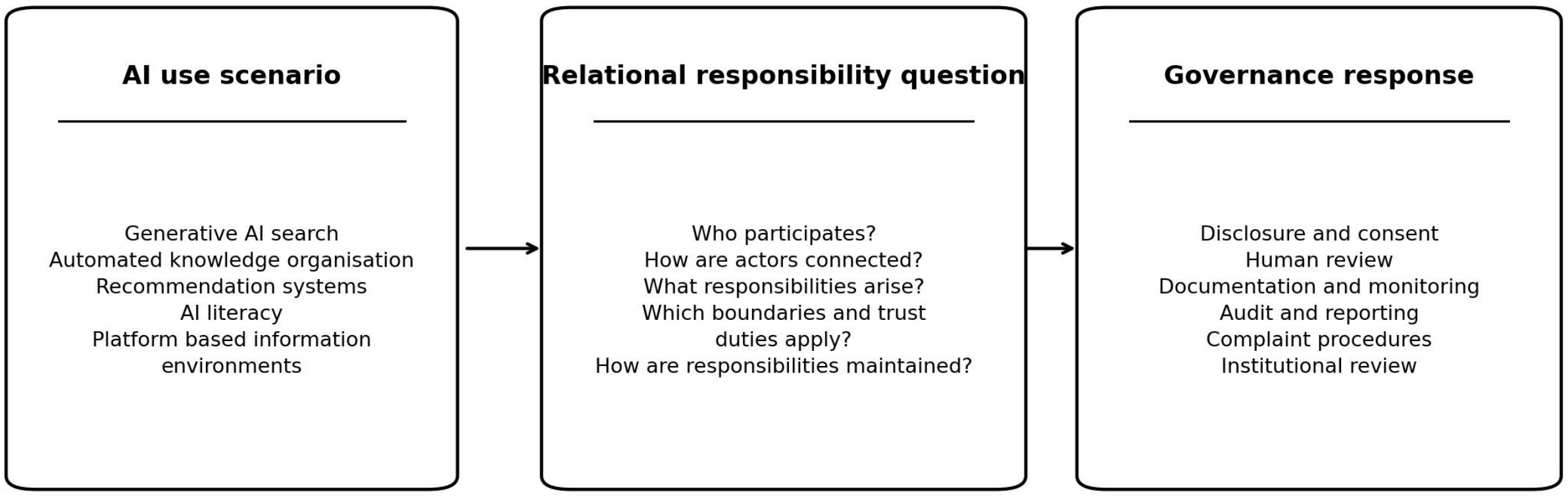

*Figure 1. Scenario mapping within CRR*

## 4. CONSTRUCTION OF THE CONFUCIAN RELATIONAL RESPONSIBILITY FRAMEWORK

### 4.1 Five responsibility categories

CRR contains five responsibility categories with distinct analytical purposes. Their ethical basis draws on the literature discussed above, and their governance formulation and organisation within CRR are developed in this study. Role responsibility begins with differentiated obligations. It asks which actors possess relevant authority, capability, knowledge, or control, and which duties follow from those positions. A model provider may hold duties concerning documentation and known limitations. A deploying institution may hold duties concerning appropriate use, supervision, procurement, and local safeguards. An information professional may hold duties concerning mediation, verification, and user guidance. Role responsibility therefore prevents responsibility from becoming an undifferentiated collective obligation.

Relational responsibility examines obligations that arise because actors affect one another through technical and institutional dependencies. A platform can rely on a model provider, an institution can rely on a platform, professionals can rely on institutional procedures, and users can rely on the resulting service. These relationships can generate additional duties of communication, verification, escalation, and correction.

Relational responsibility makes those dependencies explicit and supports analysis of responsibility across organisational boundaries.

Boundary setting responsibility concerns the limits and procedures that make AI use appropriate within a specific context. It includes disclosure practices, consent requirements, human review, restrictions on sensitive use, data access rules, escalation thresholds, and procedures for contesting system output. The category is especially relevant when an AI system is technically capable of a function that may exceed the acceptable role assigned to it within an institution.

Trust responsibility addresses the conditions under which reliance on an AI supported service can be justified and challenged. It includes reliability, explainability, verifiability, transparency, correction, and the availability of human challenge. Trust responsibility is shared across the actors who design, provide, configure, deploy, supervise, and communicate the service. It treats public trust as a governance relationship supported by accountable practices.

Coordinated accountability connects the previous categories through institutional mechanisms. Documentation records decisions and dependencies. Monitoring detects changes and failures. Audit examines processes and evidence. Reporting creates visibility across organisational boundaries. Complaint procedures create routes for challenge. Institutional review connects incidents to policy change. Coordinated accountability therefore addresses the practical problem of fragmented responsibility across an AI system.

## 4.2 Five analytical dimensions

CRR organises the five responsibility categories through a sequential structure of actors, relationships, scenarios, responsibilities, and mechanisms. These analytical dimensions provide a heuristic responsibility mapping procedure and carry no claim of empirically validated causal relations. Their purpose is to give the translated categories a consistent form for examining AI enabled services.

Actors identifies who participates in the AI system, including developers, model providers, platform providers, deploying institutions, professionals, users, policymakers, and regulators. Relationships examines connections through provision, deployment, professional practice, data flows, authority, dependency, and reliance. Scenarios locates the context and purpose of AI use. Responsibilities specifies the duties that arise through the five CRR categories. Mechanisms connects those duties to implementation, documentation, monitoring, and review.

This sequence gives CRR a practical analytical form. Analysis begins with participants and their connections, locates the use context, identifies relevant duties, and links those duties to implementation and review. The procedure can be repeated when systems, vendors, data practices, or identified risks change.

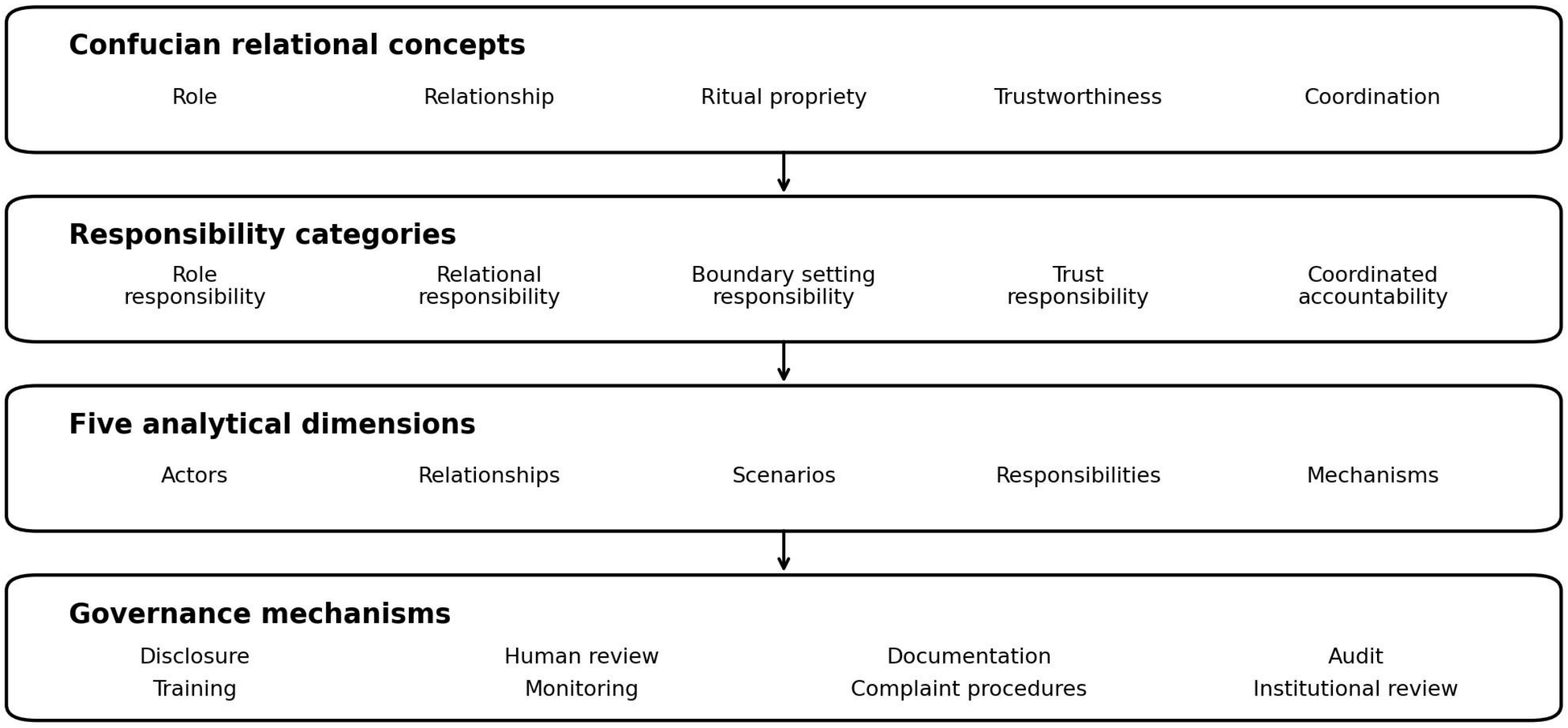

*Figure 2. The complete CRR framework*

## 5. CONCEPTUAL APPLICATION TO AI INFORMATION AND KNOWLEDGE ENVIRONMENTS

The following scenarios function as exploratory applications of the CRR mapping procedure. Each application connects participants and dependencies to context specific duties and possible governance responses. They illustrate analytical use and provide no empirical validation of the framework.

### 5.1 Generative AI search and large language models

Generative AI search combines model behaviour, retrieval choices, interface design, institutional configuration, and user interpretation. CRR begins by identifying actors such as the model provider, search platform, deploying institution, information professional, and user. It then maps dependencies among these actors. If a system produces a hallucinated answer, role responsibility asks which actors were responsible for model documentation, retrieval design, local configuration, professional supervision, and user guidance. Relational responsibility asks how those responsibilities depended on one another. Boundary setting responsibility asks whether the service disclosed the role of AI, required source checking, or restricted use in contexts where unreliable output could have serious effects. Trust responsibility asks whether users can verify claims and challenge the service. Coordinated accountability asks whether incidents are recorded, reviewed, and connected to policy or configuration changes.

### 5.2 Automated knowledge organisation and cataloguing

Automated cataloguing and AI supported knowledge organisation can reproduce or create classifications that are inaccurate, biased, or culturally inappropriate. CRR treats these outcomes as governance questions involving the model, source data, institutional standards, professional review, and the communities represented by the classification. Role responsibility assigns distinct duties for system design, local deployment, professional validation, and correction. Boundary setting responsibility can require human review for sensitive categories or culturally contested descriptions. Trust responsibility requires visible correction procedures and an explanation of how automated suggestions are used. Coordinated accountability links vendor documentation, professional records, audit, and institutional policy.

### 5.3 Recommendation systems

Recommendation systems shape information exposure through data, ranking logic, platform design, institutional settings, and user behaviour. CRR focuses on the relationships that generate this influence. Relational responsibility can map how a provider supplies ranking capabilities, how a platform configures them, how an institution chooses objectives, and how users are affected. Boundary setting responsibility can define restrictions for children, sensitive topics, or contexts where recommendation may conflict with institutional purposes. Trust responsibility can support transparency about recommendation logic at an appropriate level, opportunities for user challenge, and review of recurring bias. Monitoring and institutional review then connect these duties through coordinated accountability.

### 5.4 AI literacy and human oversight

AI literacy involves responsibilities across institutions, professionals, providers, and users. Institutions provide appropriate guidance, professionals evaluate outputs and communicate limitations, providers supply documentation and user facing information, and users engage and verify within capacities reasonably expected of them. Human oversight can then be mapped across system design, institutional procedure, professional judgement, and user education, with review duties assigned to the relevant roles and relationships.

### 5.5 Platform based information environments

Public knowledge institutions increasingly depend on external platforms, models, data services, and cloud infrastructure, creating responsibility chains across organisational boundaries. CRR maps institutional duties alongside dependencies on external providers, then connects them to procurement, documentation, monitoring, incident reporting, and review. This is especially relevant when an institution retains public service obligations while important technical decisions are controlled by an external platform provider.

### 5.6 Relational privacy curation

Relational privacy curation is a secondary application derived from CRR. Confucian scholarship on privacy has already examined relational, contextual, and intimacy based dimensions of privacy in AI and technology ethics (Chan, 2025). CRR uses this background to frame privacy curation as a continuing institutional responsibility across data collection, interpretation, access, retention, reuse, explanation, and review. The concept complements established privacy protections by adding a relational governance layer focused on how institutions and users remain connected through data practices. Its concern is the quality and accountability of that relationship across time.

Within CRR, role responsibility identifies who controls or processes data and who communicates with affected users. Relational responsibility maps dependencies among model providers, platforms, institutions, professionals, and users, including the broader effects that AI mediated decisions can have on others (Wong, 2021). Boundary setting responsibility supports data minimisation, meaningful consent, retention rules, access limits, and human review for sensitive uses. Trust responsibility supports explainable data practices, correction, and the ability to ask how information is used. Coordinated accountability connects records, monitoring, institutional review, and complaint procedures. Public knowledge environments are a useful application context because privacy expectations are closely connected to institutional trust and the purposes for which people seek information (Chan, 2025).

## 6. DISCUSSION

### 6.1 Translating relational ethics into AI responsibility

The translation developed for RQ1 yields five categories for exploratory analysis of AI accountability. Role responsibility differentiates duties by position and capacity. Relational responsibility identifies duties created through dependency and interaction. Boundary setting responsibility specifies limits and procedures. Trust responsibility addresses conditions for justified reliance and challenge. Coordinated accountability connects dispersed duties through documentation, monitoring, review, and answerability. Scholarship has already applied Confucian resources to role ethics, ritual, trustworthy AI, and broader questions of AI and technology ethics (D’Ambrosio, 2023; Seok, 2024; Wang, 2021; Wong, 2025; Wong & Wang, 2021; Zhu et al., 2019). CRR brings these selected resources into one provisional responsibility vocabulary for governance analysis.

The categories also distinguish shared influence from equal responsibility. Several participants may shape the same outcome while carrying different duties because their capacities and authority differ. This helps preserve differentiated accountability when technical provision, institutional deployment, professional supervision, and user reliance are connected.

### 6.2 Applying CRR to distributed AI governance

RQ2 is explored by organising the translated categories through actors, relationships, scenarios, responsibilities, and mechanisms. This sequence makes complex accountability traceable as a structured mapping exercise. Transparency can be examined by identifying who should disclose which information, to whom, and through which procedure. Human oversight can be examined by locating the responsible role, the condition that triggers review, the available evidence, and the escalation route. Documentation, monitoring, audit, reporting, complaint procedures, and institutional review provide candidate mechanisms for connecting identified duties to governance practice.

The scenario applications indicate where this mapping procedure may inform policy development, procurement review, internal governance, AI auditing, training, and incident response. These examples remain conceptual illustrations. Institutions would need to evaluate which mechanisms fit a specific system, risk profile, legal setting, and public function. The exploratory orientation is compatible with current attention to lifecycle governance and institutional duties (European Union, 2024; OECD, 2024; United Nations, 2024).

### 6.3 Where CRR is particularly useful

CRR is particularly relevant in environments with multiple actors, external vendors, public trust obligations, sensitive information, and institutional responsibility. Public knowledge institutions provide a clear example because they may depend on commercial AI providers while retaining duties to users and communities. Educational information environments create similar relationships among platforms, institutions, educators, students, and regulators. AI supported public services can also involve complex responsibility chains when technical provision and public accountability are located in different organisations.

The framework may be especially useful at boundaries between organisations. Vendor relationships can obscure who is responsible for documentation, monitoring, model changes, data use, complaint handling, and corrective action. CRR makes these questions explicit by mapping role responsibility and relational responsibility first, then connecting them to boundary setting, trust, and coordinated accountability. This emphasis supports institutional accountability in settings where technical control and public responsibility are distributed unevenly.

### 6.4 What are the limits of CRR

CRR remains an exploratory conceptual framework. Its categories have not undergone empirical validation, and the scenario applications provide structured illustrations without evidence of effects on governance outcomes. The five selected Confucian concepts form a purposive conceptual sample shaped by the responsibility problem addressed here. Chinese and Confucian AI ethics scholarship covers a wider range of concepts and normative concerns (D’Ambrosio, 2023; Seok, 2024; Song, 2021; Zhu, 2024). Institutional and cultural contexts may also alter how roles, dependencies, authority, trust, and accountability are interpreted.

CRR also requires careful examination alongside governance traditions that give strong weight to individual rights, autonomy, legal entitlements, and procedural safeguards. In regulated settings, rights based and risk based requirements remain binding, including duties established through instruments such as the European Union AI Act (European Union, 2024). Relational analysis can add a governance layer by tracing duties created through institutional roles and dependencies. Privacy, equality, due process, and routes for individual challenge remain central protections. Comparative research shows that similar AI ethics terms can acquire different normative meanings across governance contexts (Fung & Etienne, 2023), while Confucian privacy analysis cautions against simple cultural dichotomies (Chan, 2025). Future work should examine areas of convergence, tension, and practical compatibility across cultural and legal settings.

## 7. CONTRIBUTIONS OF THE STUDY

The theoretical contribution is the development of CRR as a relational responsibility framework for AI governance. The analytical contribution is the translation of selected Confucian concepts into five governance categories: role responsibility, relational responsibility, boundary setting responsibility, trust responsibility, and coordinated accountability. The methodological contribution is the combination of conceptual analysis, governance translation, and scenario mapping as a transparent process for theory and model development. The applied contribution is the conceptual application of CRR to AI supported information and knowledge environments, including generative AI search, automated knowledge organisation, recommendation systems, AI literacy, platform based information environments, and relational privacy curation.

## 8. LIMITATIONS AND FUTURE RESEARCH

The evidentiary boundary of this study follows from its exploratory conceptual design. CRR has not undergone empirical validation. Its current applications are concentrated in information and knowledge environments, with library settings providing several developed illustrations. The philosophical translation is interpretive, the conceptual sample is bounded, and the framework has not yet been compared systematically with a broad range of established AI governance models. Stakeholder acceptance, organisational feasibility, legal compatibility, and cross cultural transfer remain open questions.

Future research can evaluate CRR through expert interviews, expert focus groups, Delphi studies with AI ethics and governance practitioners, AI governance case studies, institutional implementation studies, policy mapping, stakeholder evaluation, comparative framework analysis, and cross cultural testing. Real world studies of AI procurement and deployment in libraries and other public knowledge institutions could examine whether the proposed categories help participants identify responsibilities and governance gaps. Later work may develop CRR based assessment instruments after the conceptual categories have undergone stakeholder and empirical evaluation.

## 9. CONCLUSION

This exploratory theory and model development study translated five selected Confucian relational concepts into responsibility categories for AI governance. Role became role responsibility, relationship became relational responsibility, ritual propriety became boundary setting responsibility, trustworthiness became trust responsibility, and coordination became coordinated accountability. The selection functions as a bounded conceptual baseline, and the five translations provide the provisional responsibility vocabulary developed in response to RQ1.

For RQ2, the five categories were organised through actors, relationships, scenarios, responsibilities, and mechanisms to form CRR as a heuristic responsibility mapping framework. Exploratory applications to generative AI search, automated knowledge organisation, recommendation systems, AI literacy, platform based information environments, and relational privacy curation illustrate how the procedure can connect an AI use context to specific duties and possible governance responses.

CRR contributes an exploratory relational model for analysing accountability across complex AI environments. Its current value lies in providing a transparent conceptual starting point for questions that can be examined empirically, institutionally, legally, and across cultural contexts. Broader applicability and practical usefulness depend on future stakeholder evaluation and validation studies.